# A minimal model of the ovarian reserve and the effect of interventions

Glen Pridham[1], Tomer Levy[1], Yael Lebel[1], Avi Mayo[1], Yoav Hayut[1], Uri Alon[1,*]

[1]Dept. Molecular Cell Biology, Weizmann Institute of Science; Rehovot, 7610001, Israel

*Corresponding author. Email address: urialonw@gmail.com

## Abstract

The ovarian reserve is one of the first functions to fail in human aging. Understanding the dynamics of the reserve offers an opportunity to understand organ aging and to devise strategies to prevent early menopause and extend fertility. However, the decline of the reserve is not fully understood. It is caused by complex interacting processes, including age-dependent follicle death by atresia and negative feedback control of activation rate by the hormone anti-Müllerian hormone (AMH), secreted from growing follicles. The relative importance of these processes and their effects on observed health outcomes are unclear. Here we develop a minimal mechanistic model of the ovarian reserve, incorporating exponentially rising atresia and AMH feedback. We find that reserve is lost mainly by activation at young ages and by atresia at old ages. Age of menopause is determined in large part by the initial ovarian reserve, which varies tenfold between individuals. We show how menopause timing is accelerated by chemotherapy or surgical removal of one ovary, due to a step like reduction in reserve. Conversely, AMH-mimicking drugs strengthen the feedback and delay menopause, and are predicted to have larger effects the smaller the initial reserve, such as in premature ovarian insufficiency. This minimal model captures a wide range of clinically relevant features of fertility with a small number of understandable parameters, and can help to design strategies to improve female health.

## Introduction

Human females are born with a reserve of about a million primordial follicles, with about ten fold variation between individuals[1]. Since no new follicles are made, as follicles are activated – recruited to grow and potentially ovulate – the reserve decreases with age. When remaining reserve is low, cycles become disrupted and finally cease, marking the onset of menopause[2]. Understanding the dynamics of human ovarian reserve is important for promoting women’s

health – diagnosing and preventing premature ovarian failure, and designing approaches to prolong fertility.

The dynamics of the ovarian reserve are caused by complex interacting processes[2,3]. Primordial follicles die by atresia at a rate that is hard to estimate in humans. Their activation rate is controlled by a negative feedback loop, in which growing follicles secrete anti-Müllerian hormone (AMH) that reduces activation rate[3–5]. The relative contribution of activation flux, atresia and feedback regulation on the reserve are not well understood. Similarly, we lack understanding of the factors that affect menopause timing, including chemotherapy[6], surgical removal of one ovary[7], and potential AMH-mimicking drugs[3,8]. Existing systems-level mathematical models are either descriptive equations without a mechanistic foundation (such as the influential Faddy et al[9] ‘broken-stick’ biexponential model), or do not include feedback and initial endowment effects[1,10–13]. Recently Lawley and Johnson (2026)[1,10–13] showed that an exponentially increasing rate of follicle loss can explain the relatively narrow distribution of menopause ages despite large variation in initial reserve, but their model lacks feedback and underestimates the observed variation in ovarian reserve with age. A comprehensive yet understandable systems-level model for the dynamics of the reserve can thus help clarify both basic biology and the effects of interventions.

Here we present a deliberately minimal model for the human ovarian reserve, that includes feedback, age-dependent atresia, and individual differences in initial reserve. We compare this to a wide range of quantitative datasets including ovarian follicle counts, AMH decline trajectories, age of menopause distributions, impact of chemotherapy and unilateral oophorectomy. We use the model to understand the main factors that affect menopause timing, and to predict the effect of future AMH-mimics and gerotherapeutic approaches to prolong fertility. We thus aim for a description that explains many features of the reserve with a small number of understandable parameters.

# Results

## Minimal model of ovarian reserve

We model the dynamics of the non-growing (dormant) follicle population D(t). Dormant follicles are lost in two ways - atresia (cell death) and activation into growing follicles. Activation is inhibited by AMH which is secreted by the growing follicles. The larger the reserve D, the higher the flux of growing follicles and thus the more AMH is produced. We thus posit that the feedback is effectively an auto-inhibitory loop with Michaelis-Menten kinetics (model selection preferred this model to a more detailed model with an additional growing follicle compartment, see SI Section S1):

$$\frac{dD}{dt} = -r(t)D - \frac{p}{1+D/K}D.$$

here $r(t)$ is the rate of follicle death by atresia, $p$ is the maximal activation flux, and $K$ is the halfway point for the autoinhibitory feedback loop.

The feedback term is stronger after puberty than before puberty, because AMH is produced at about 2-fold higher levels after puberty[14–16] (SI Section S2). This is because after puberty elevated follicle-stimulating hormone (FSH) generates larger antral follicles that secrete more AMH[15,16]. We model the change in AMH per activated oocyte by changing the halfway point $K$, setting $K \rightarrow K\,g(t)$, where $g(t)$ is a sigmoidal function that rises by a factor of 2 after puberty (Methods). We are primarily interested in post-adulthood reproduction but require the puberty correction to accurately track initial ovarian reserve. The model could alternatively start with the reserve at age 20 as an initial condition, at which point the effects of puberty are no longer apparent.

To model the menopause distribution, we model the probability to be after menopause $P_{meno}$. Previous models assumed that menopause occurs when $D \approx 1000$, following Faddy’s landmark broken-stick model[9]. We instead reason that menopause occurs when activation flux is insufficient, and allow for stochastic effects of low number variation[10], and other biological factors, so that menopause distribution is a soft threshold on activation flux. We posit a Hill-like dependence

$$P_{meno} = \frac{1}{1+(f/K_m)^{n_m}},$$

where the activation flux is $f = pD/(1 + D/K)$, $n_m$ is the Hill coefficient that controls steepness, and $K_m$ is the flux at median menopause probability. We also assume AMH is directly proportional to this flux, $AMH = af$ (see Fig 1).

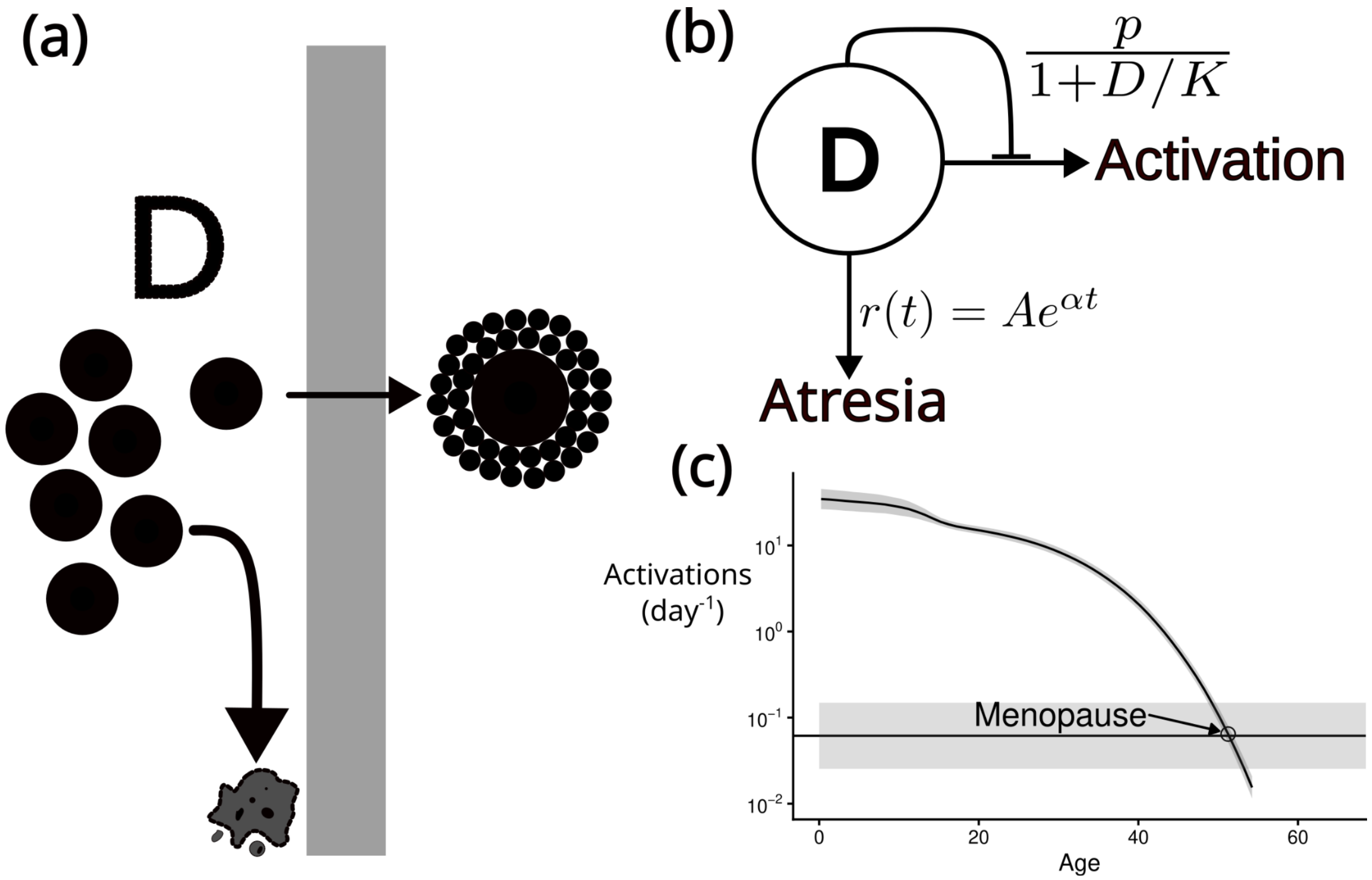

**Fig 1. Minimal ovarian reserve model schematic.** **(a)** Illustration. We model changes to the ovarian reserve, D, caused by atresia (irregular blob) or activation and growth (leaving the cortex, grey band). **(b)** Circuit diagram of model. **(c)** Menopause occurs when activation flux falls below a threshold that has some variability that accounts for stochastic and individual differences.

To obtain best fit parameters, we fit the model to three data sources – the non-growing follicle count data from autopsies and elective oophorectomies[1], the age of natural menopause distribution and AMH blood tests as a function of age(both NHANES; National Health And Nutrition Exam Survey[17]) . Using these three data sources allowed us to identify all model parameters (SI Section S3). We fitted the atresia rate $r(t)$, activation rate $p$ and feedback half-way point $K$, as well as the menopause onset parameters $K_m$ and $n_m$, and the puberty scale parameter $g_0$. For $r(t)$ we used a Gompertz function $r = A \exp(\alpha t)$, that was selected over other functions including a flexible spline and a Weibull form (SI Section S1). Fitting was by maximizing the combined likelihood function.

The best fit parameters are shown in Table 1. The fit is good for all three data sources. The model reproduces the age of menopause distribution well ($R^2=0.93$), with a wide left hand tail of early menopause and a sharp right hand tail of late menopause. It captures the convex drop of non-growing follicles including its growing variance. It gives the flat then declining profile of AMH and its rising then falling variance. Reduced Chi-squared was 0.9 for follicles, 1.6 for AMH and 1.0 for menopause, using randomized quantile residuals[18], where 1 indicates a perfectly calibrated model (<1 indicates over-estimated dispersion, >1 indicates under-estimated dispersion). Normalized by standard deviation, the test root-mean-squared error (95% CI) was: follicles 0.56 (0.48-0.63), AMH 0.47 (0.45-0.49), menopause cumulative prevalence 0.07 (0.02-0.11).

The purpose of our model is to generate realistic behaviour *in silico,* so its performance is best measured by its ability to emulate nature, including reproducing observed statistics and the effects of interventions.

**Table 1: Best fit parameter values.** confidence intervals are 100-repeat bootstrap estimates (median ± 1.96·median absolute deviation). Units are dormant follicles per ovary following prior convention[1], total is scaled by 2.

| Parameter | Meaning | Best fit value (95% CI) | Notes |
| --- | --- | --- | --- |
| **Minimal model parameters** | | | |
| A | Intercept of Gompertz-like atresia | 0.85 (0.31–2.33) $10^{-5}$ $day^{-1}$ | |
| $\alpha$ | Exponential slope of Gompertz-like atresia | 0.087 (0.071–0.103) $year^{-1}$ | USA 2000 mortality: 0.0918 (0.0914–0.0921)[i].[19] |
| p | Maximal activation rate | 43 (26–70) $10^{-5}$ $day^{-1}$ | |
| K | Reserve at AMH feedback halfway point | 0.59 (0.30–1.17) $\cdot 10^5$ | |
| n | Hill coefficient for activation feedback | 1 (fit separately) | Inferred from AMH dose-response data[20,21] (SI Section S4). |
| **Menopause distribution parameters** | | | |
| $K_m$ | Activation flux with 50% probability of menopause | 0.062 (0.040–0.096) D $day^{-1}$ $ovary^{-1}$ | ~4 activations/28 days |
| $n_m$ | Hill coefficient of menopause probability function | 0.80 (0.69–0.91) | |
| **Initial endowment of ovarian reserve (log-normal distribution)** | | | |
| $D_0$ | Initial endowment of dormant follicles | 3.3 (2.6–4.2) $\cdot 10^5$ $ovary^{-1}$<br><br>Age 20: $1 \cdot 10^5$ $ovary^{-1}$ (model) | Fitted to digitized ovarian count data ages 0-25 months (median age: 1 month, IQR:0-25)[1]. |
| $\sigma_D$ | Standard deviation of initial endowment on log scale, $\ln(D_0)$ | 0.44 (0.26–0.62)<br><br>Age 20: 0.82 (model) | Fitted to digitized ovarian count data ages 0-25 months (median age: 1 month, IQR:0-25)[1]. |
| **Puberty parameter** | | | |
| $g_0$ | AMH secretion efficiency from puberty | 1.8 (0.9–3.5) | Follicle size data[16] implies AMH secretion rate is approximately 1.8x higher per follicle in adults (SI Section S2). |

[i]USA 2000 was estimated from 1 year lifetable data[19] for years 1990 to 2010 using females in the age range 40–90.

The best-fit feedback halfway point K is about $10^5$ non-growing follicles (CI 0.30–1.17$\cdot 10^5$ per ovary), corresponding roughly to age 25 at which the reserve starts a downward bend (age 25 is when the follicular phase speeds up[22], likely due to reduction of number of growing follicles as they secrete inhibin B in addition to AMH[23]). The activation rate at age 25 is about 20/day summed over the two ovaries. We note that estimates in the literature of 30 activations/day were based on the total rate of loss of reserve[1], which include both atresia and activation, and are thus inflated by the rate of atresia. Thus the actual number of activations per day has not been experimentally established.

Both age-dependent atresia and AMH feedback terms, namely the $r(t)$ and $p$ terms, are essential for good fits. In the plot of log-reserve versus age, an atresia-only equation $dD/dt = -r(t)D$ would result in parallel lines and the variance would always equal the variance of the initial endowment ($0.44^2$ log units). Indeed, fits with a model that has constant atresia rate ($r = const$) are markedly worse (ΔBIC>30 for D), greatly underestimating the convexity of the drop with age.

Fits without the activation flux (p=0) are markedly worse too (ΔBIC>140 for D), because variance of log D does not grow with age as opposed to the data. The feedback term is important for variance because it amplifies the effect of the initial endowment. Those with a small initial reserve reach the feedback halfway point K at younger ages, leading to accelerated loss. They face a double hit for accelerated menopause – both a modest endowment and an earlier acceleration of loss. Note that follicle counting error cannot explain the observed increase in variance because it was already observable by age 25, but counting error is constant until approximately age 45 (when total follicle counts drop to ≤ 3000.[24])

Fixing the menopause-onset steepness to $n_m = 1$ rather than fitting it markedly worsened the premature-menopause tail (ΔBIC=100 for menopause timing), confirming that this tail is informative about $n_m$. We fit a flexible model for $r(t)$ and found similarity to exponential (Gompertz) rise with age after approximately age 40 (SI Section S1), where the atresia term becomes important for predicting D.

Notably, the exponential slope of atresia is ~0.09/year which is similar to human mortality Gompertz slope (0.0918±0.0002)/year. It is also similar to the exponential slope of the prevalence of oocyte aneuploidy, alpha=0.094/yr (95% CI: 0.090-0.099/y; including only after age 30 with minimum 5 cohorts). This convergence of rates is seen in Fig 2e.

The observed strict limit on menopause age (approx age 65) is due to the exponential acceleration of atresia that reaches approximately 50% atresia/year by age 60 (Fig 2e).

The model fit suggests that menopause occurs when the activation flux drops to about $K_m = 22$ activations/year/ovary on average, with $n_m$=0.80 yielding an interquartile range of 9-54 activations/year/ovary. The value of $K_m = 22$ activations per year per ovary (44 /year total), equivalent to ~4 activations/cycle in total, makes sense for menopause onset because ~70% of the germinating follicles die before reaching the follicular phase of the cycle[25], providing on the order of one candidate follicle for ovulation per cycle around the time of the final menstrual period[10].

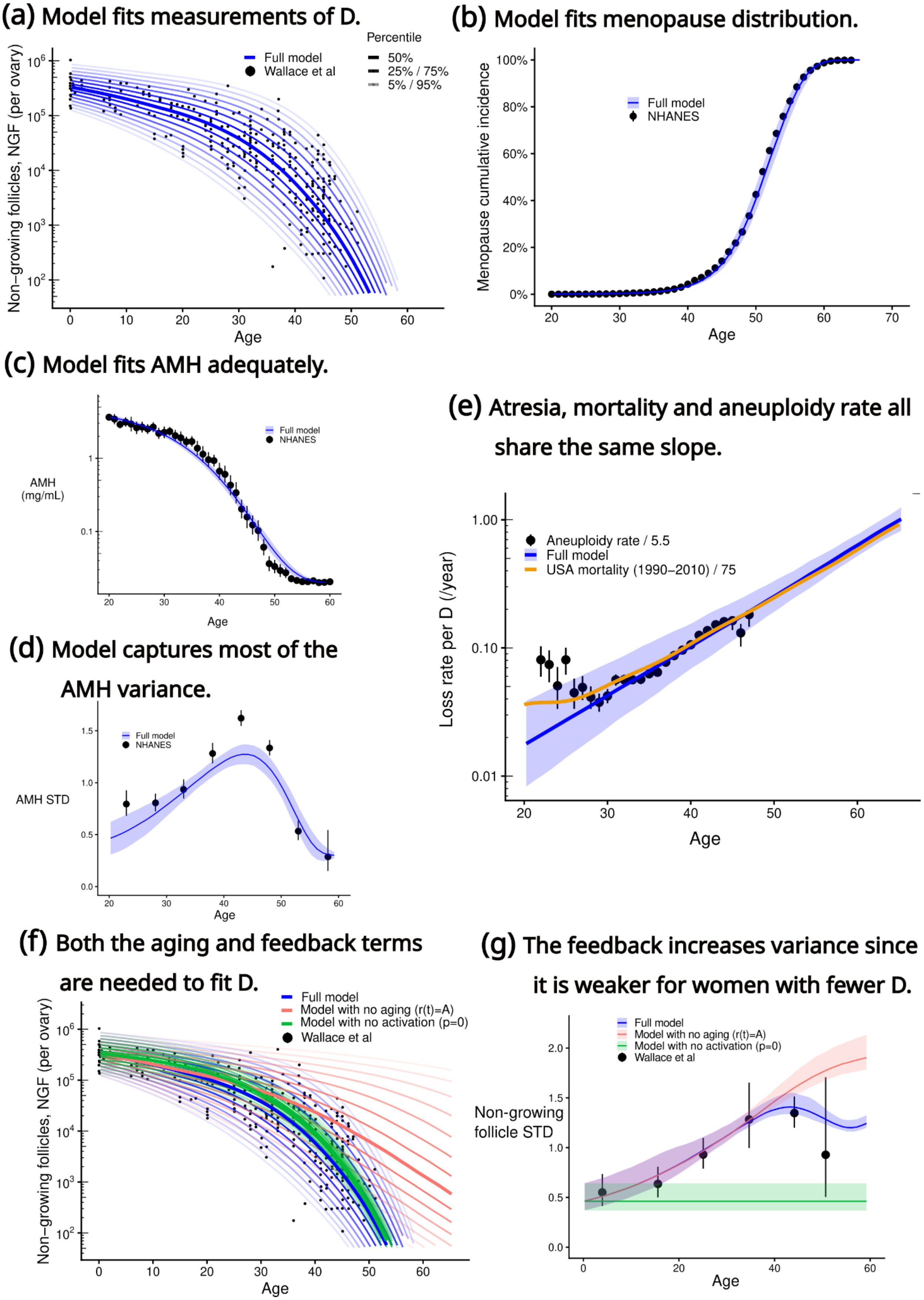

(a) Model fits measurements of D.
Non−growing follicles, NGF (per ovary)
$10^6$
$10^5$
$10^4$
$10^3$
$10^2$
0 10 20 30 40 50 60
Age
Full model
Wallace et al
Percentile
50%
25% / 75%
5% / 95%

(b) Model fits menopause distribution.
Menopause cumulative incidence
100%
80%
60%
40%
20%
0%
20 30 40 50 60 70
Age
Full model
NHANES

(c) Model fits AMH adequately.
AMH (mg/mL)
1
0.1
20 30 40 50 60
Age
Full model
NHANES

(d) Model captures most of the AMH variance.
AMH STD
1.5
1.0
0.5
0.0
20 30 40 50 60
Age
Full model
NHANES

(e) Atresia, mortality and aneuploidy rate all share the same slope.
Loss rate per D (/year)
1.00
0.10
0.01
20 30 40 50 60
Age
Aneuploidy rate / 5.5
Full model
USA mortality (1990−2010) / 75

(f) Both the aging and feedback terms are needed to fit D.
Non−growing follicles, NGF (per ovary)
$10^6$
$10^5$
$10^4$
$10^3$
$10^2$
0 10 20 30 40 50 60
Age
Full model
Model with no aging (r(t)=A)
Model with no activation (p=0)
Wallace et al

(g) The feedback increases variance since it is weaker for women with fewer D.
Non-growing follicle STD
2.0
1.5
1.0
0.5
0.0
0 20 40 60
Age
Full model
Model with no aging (r(t)=A)
Model with no activation (p=0)
Wallace et al

**Fig 2. Minimal model with heterogeneity in initial ovarian reserve fits observed distribution per age of non-growing follicles, AMH and menopause timing.** Age-dependent atresia increase causes accelerated removal after age 40. Feedback from growing follicles increases the variance with age. **(a)** fitted model (blue lines) fits data (black points) excellently, capturing both the dispersion and trend/curvature. Each line is a different initial reserve picked by Gaussian quadrature rules (transparency ~ relative probability), parameters are in Table 1. **(b)** fitted model (blue line) fits menopause cumulative incidence of natural menopause excellently compared NHANES data (errors too small to see; smoothed with 1 STD Gaussian noise). **(c)** fitted model (blue line) fits observed average AMH trajectory well, although it is notably not as steep at late ages. **(d)** The AMH standard deviation grows with age (NHANES), this shape is recapitulated by the model despite originating entirely from differences in ovarian reserve dynamics (plus constant noise of 0.3). **(e)** best fit atresia rate, $r(t)$ compared with USA lifetable mortality data[19] and aneuploidy rate[26] showing very similar slopes (division is a constant shift on log-scale). **(f)** Perturbing the model by excluding either the aging term (red; wrong curvature) or the recruitment term (green; wrong dispersion) illustrates the features associated with each term. Note that the $\log(D)$ lines in Model without activation (green) are parallel, as seen by the constant STD in (g). **(g)** the observed increase in variance (black points) is due to the activation term that causes women with low initial endowment to have weaker feedback (note: the variance includes conservative estimate of 0.15 counting noise[24]). Bands are 95% CI.

## Decline of ovarian reserve is primarily due to activation at young ages and atresia at older ages

We now use the model to dissect the sources of decline of the ovarian reserve – atresia versus activation – which are difficult to determine experimentally. We find that activation flux dominates before puberty. Then until the age of about 40, flux and atresia are balanced with an atresia/flux ratio of about 0.5. After age 45, atresia dominates by a factor that grows with age reaching about 2 around menopause (Fig 3a,b).

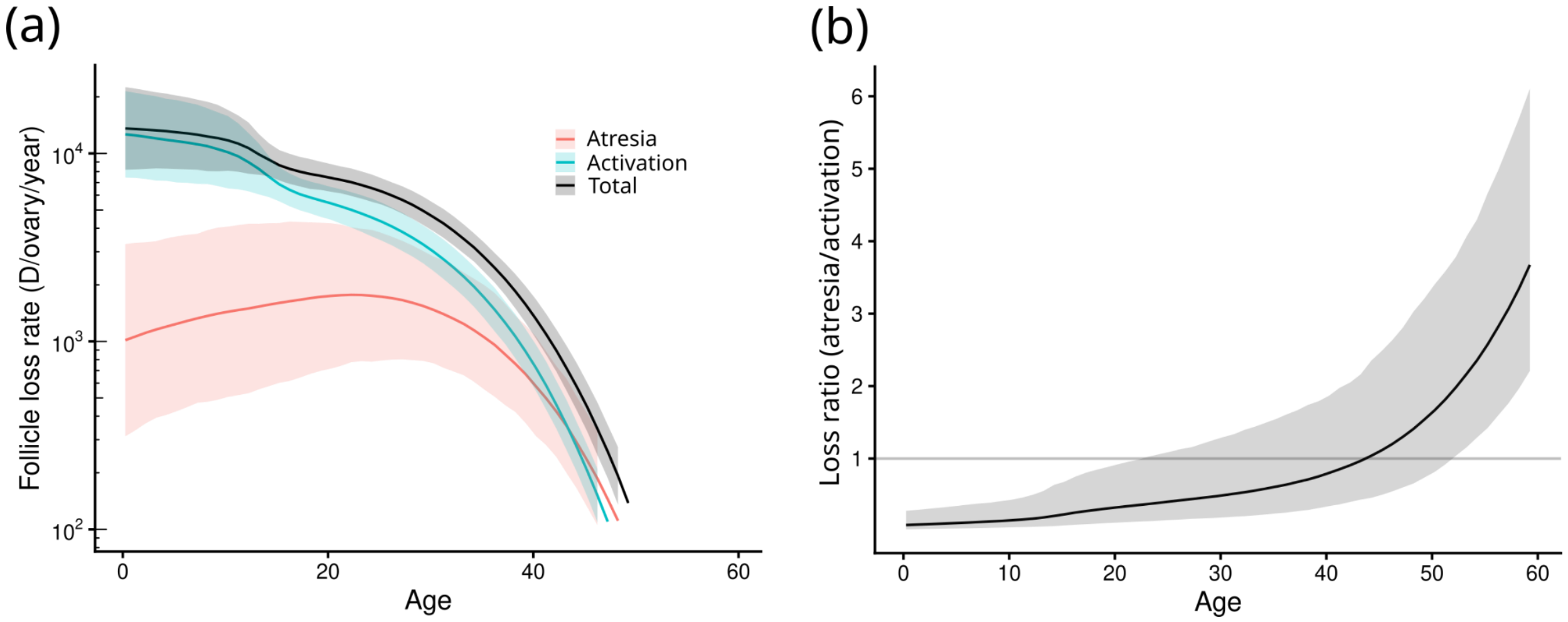

**Fig 3. Model estimates indicate that activation dominates loss until old ages when atresia overtakes at approximately age 45.** The exponentially-steep age dependence of atresia makes menopause after age 60 extremely unlikely. **(a)** Model estimates for loss rates. **(b)** Ratio of model loss rates. Bands are 95% CI.

## Initial ovarian reserve (endowment) is a major determinant of age of natural menopause

We next considered the origin of the variation in the age of natural menopause**.** There are two sources of variation – the variation in initial ovarian reserve (endowment), and the variation in all other processes, including stochastic effects at low follicle numbers[10] summarized by the width of the menopause function $P_{meno}$. Our model predicts that the lower the initial endowment, the earlier menopause (Fig 4a), and the initial reserve at the 25th and 75th percentiles approximately span the interquartile range of menopause ages in NHANES.

We find that the initial endowment explains about half (34-60%; 95% CI) of the variation in the age of natural menopause (Fig 4b). Probability of premature ovarian insufficiency (POI defined by menopause before age 40) is exponentially more likely at the lower tail of initial reserve (Fig 4c). Individuals with low reserve are predicted to lose reserve even faster due to the feedback term (Fig 4d).

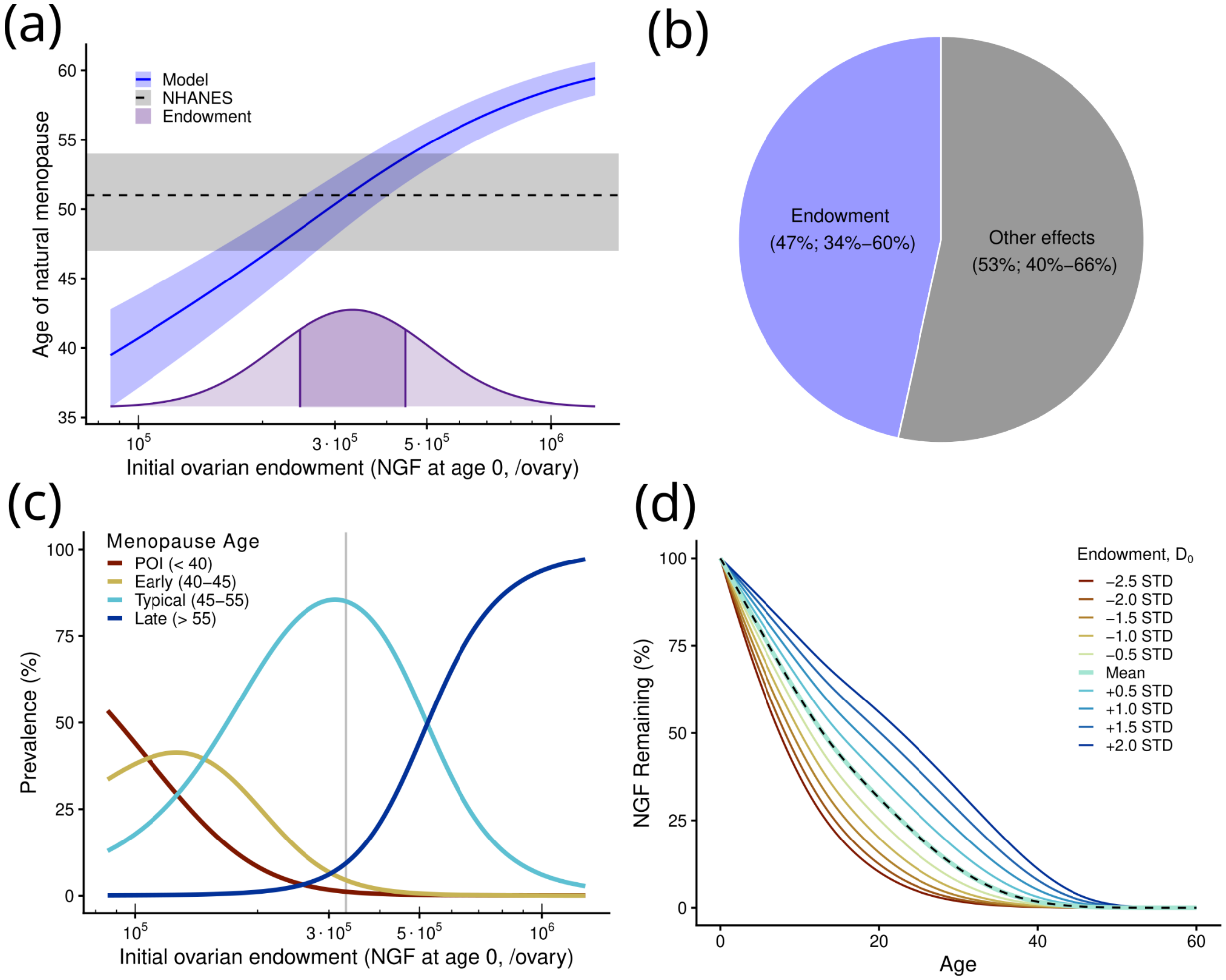

**Fig 4. Model indicates that initial endowment is a major factor in determining age of natural menopause, with low initial reserve seeing faster relative depletion. (a)** Model prediction for median (IQR) age of natural menopause as a function of initial reserve compared with the population-level median (IQR) from NHANES. Note the saturating near age 60 due to the exponential aging term. **(b)** Our model predicts approximately 50% of the observed variance in menopause timing is due to initial endowment. **(c)** Model prediction for menopause timing as a function of initial endowment (grey line is mean endowment). **(d)** We see a clear widening of ovarian reserve with age due to the activation feedback. Individuals with reduced reserve have weaker feedback making them lose reserve faster, leading to a rich-get-richer/poor-get-poorer phenomenon. All lines collapse if the activation feedback term is set to 0. (b) included model uncertainty in parameters.

**Removal of one ovary accelerates menopause with larger effects the earlier the removal**

As a test to the model, we explored the effect of removing one ovary (unilateral oophorectomy), which causes a two-fold step-like reduction in the non-growing follicle reserve (Fig 5a). The model predicts that removing half of the reserve leads to earlier menopause (Fig 5b). Notably, the younger the age at which an ovary is removed, the larger the acceleration of menopause – about 3 years when removal is at age 20, 2 years at age 35 and 1 year at age 45 (Fig 5c,d).

We compared this with data on menopause age of women who have undergone unilateral oophorectomy by Brennand et al[27] and Rosendahl et al[28]. We find good agreement with the model prediction (Fig 5cd) – menopause is accelerated by 2-4 years when one ovary is removed at age 20, and by about a year at age 50. Previously models have consistently over-estimated the observed effect of unilateral oophorectomy, that we resolve.[7]

Fig 5b explores the predicted effect of step-like removal of D at varying extents and ages.

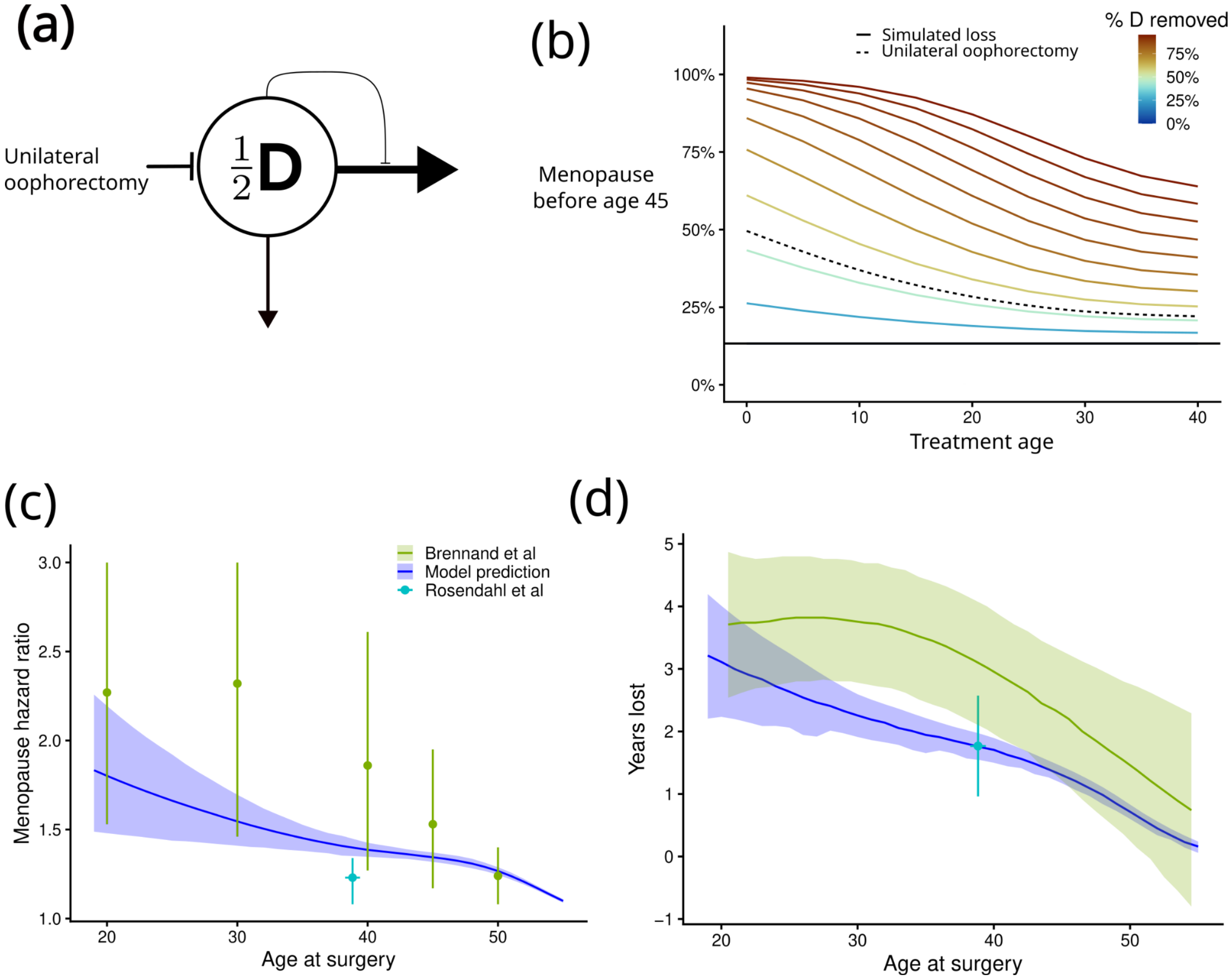

**Fig 5. Age of menopause versus surgery age for removal of one ovary (unilateral oophorectomy).** Our model predictions fit the observational data (c,d). Our results are consistent with the 1-2 year loss typically observed[7] and are markedly lower than previous predictions[7] using either the Faddy and Gosden model[12] (~10 years) or the Hansen model[11] (~5 years). **(a)** Schematic, the reserve is suddenly halved at surgery, weakening the feedback (thinned) and thus increasing activation rate. **(b)** Generalized model prediction for removing 25-95% of dormant follicles (dashed line is unilateral oophorectomy). **(c)** Menopause timing hazard ratio due to unilateral oophorectomy. **(d)** Mean years lost (earlier menopause). Brennand (green line) is median years; model predictions were visually similar for median vs mean (not shown)**.** Bands are 95% CI. (c,d) include parameter uncertainty.

# Chemotherapy effect on menopause rises with age because it acts through the atresia mechanism

Chemotherapy causes earlier menopause, with an age dependent pattern – the later the chemotherapy the larger the speedup in menopause[6,29]. This is reminiscent of unilateral oophorectomy, but with the opposite age dependence. We provide a biological foundation for the epidemiological observation that age is a key risk factor for loss of ovarian function due to chemotherapy[6].

In the model, such an increasing age effect means that the atresia rate $r(t)$ is affected by the treatment. We compared the model to data by Swerdlow et al on at least 6 cycles of alkylating chemotherapy at different ages, without radiotherapy. The data are best fit by transiently increasing atresia for the treatment duration. Our model can capture this effect by representing chemotherapy as a period of increased atresia rate, A, by approximately 180x for 6 months (Fig 6). These changes are also equivalent to “adding 58 years of age” for 6 months, $A \exp(\alpha t) \rightarrow A \exp(\alpha(t + dt))$, with dt~58 years. No other parameter fit this trend, the second best fit was to increase $\alpha$ but it was a much worse fit ($\Delta BIC > 10^3$).

The fraction of non-growing follicles D killed by the treatment is predicted to rise from about 50% (95% CI: 36-70%) for treatment at age 10, to 95% (95% CI: 84-99.5%) for treatment at age 27 (Fig. 6b). Such a high kill fraction is plausible, although it has not been accurately measured with full ovary counts; biopsies have shown death rates over 50% for markedly lower dosages than we consider (~3 cycles vs ≥6)[30].

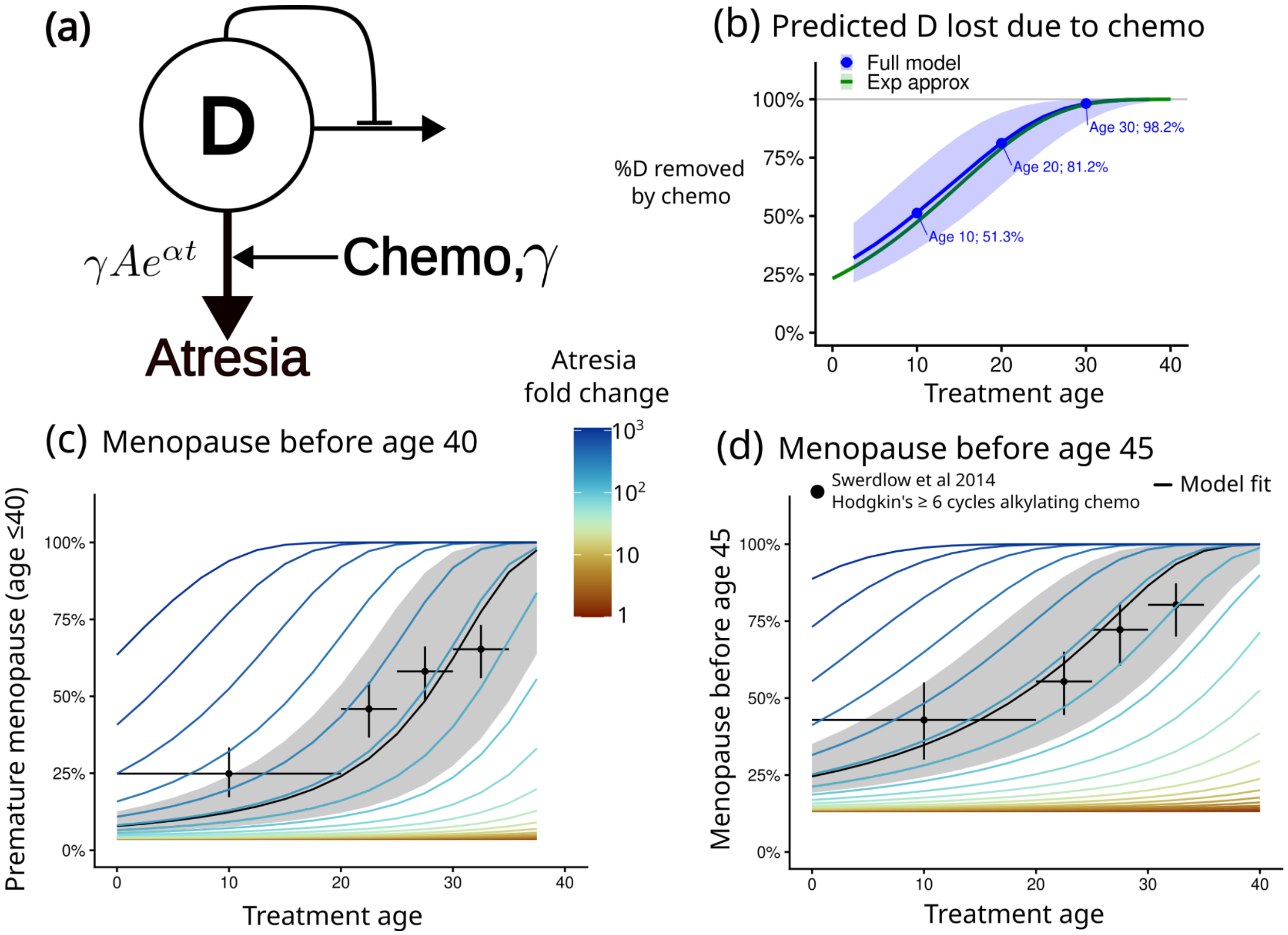

**Fig 6. The increase in early menopause prevalence with chemo treatment age is captured by a transient increase in atresia.** **(a)** Schematic of the inferred action of chemo. **(b)** Estimated loss of dormant follicles during chemo. Full model prediction (blue) and exponential approximation $\Delta D = 1 - \exp(-Ae^{\alpha t}\gamma\Delta t)$ where $\gamma$ is the atresia fold-change (fit parameter) and $\Delta t = 0.5\ years$ is the duration of chemo (green). **(c,d)** Model fits observed age-dependence of chemotherapy well (black line with 95% CI) as 6 months of greatly increased atresia. In our model this is only possible through atresia because it becomes stronger with age. Best fit: increased atresia by 180x (95% CI: 68-480), equivalent in the model to adding ΔEffective Age = $\log(180)/\alpha$ = 58 years (95% CI: 47-70) to the person’s age for 6 months to simulate chemo. Bands are 95% CI.

## Model predicts that AMH receptor agonists delay menopause primarily in those with low, but not very low, reserve

AMH-receptor agonists are a drug class in preclinical development[4,31]. We model the drugs as a fold-change in the feedback halfway parameter K. The drugs delay menopause in the model. The magnitude of the delay depends on the dosage and initial reserve.

We modelled continuous treatment from age 20 onwards, with a dose equivalent to raising AMH by a factor of 1 to 1000. At a dose equivalent to 100-fold AMH increase, the maximum delay of menopause is about 6 years at intermediate-low initial reserve, which would give natural menopause at age 45, and is smaller for the upper and lower tails of initial reserve – an inverse U-shaped curve (Fig 7c). The reason for the U shape is that high effective AMH reduces activation flux and can push both low and high initial reserve individuals into menopause.

For example, a low initial reserve of $D_0$=80,000/ovary in the model leads to an average menopause at age 39 (premature ovarian insufficiency). A 60-fold equivalent AMH agonist delays menopause by 5 years to age 45. In contrast, an individual with large reserve ($D_0$=700,000/ovary) has an average age of natural menopause in the model at age 57, and a similar dose of the agonist would delay menopause by only 5 months.

At higher doses, menopause is accelerated due to the suppression of activation – a reversible effect if the drug is stopped. At lower doses the delay is small, especially for those with low to intermediate initial reserve. One potential solution to the biphasic effects of AMH is to change the dosage over time, such as by giving the treatment during a window. For example, treating from the window ages 20-35 removes the biphasic effects and shows instead a monotonic delay of menopause with increasing dosages for all initial reserves (Fig 7d)

The reason why AMH-mimicry delays menopause more in individuals with low initial reserve is that by age 45, if initial reserve was large enough for ovulation to be preserved, atresia is now the dominant factor in ovarian loss, and AMH feedback has a smaller effect.

To verify that our feedback is calibrated to simulate the effects of AMH, we compared our human model to hetero- and homo-zygous AMH knockout mice across multiple studies[5,32,33]. We used the same model and parameters, but rescaled time by a factor of 1/24 to match the faster slope of follicle loss during the young phase (log-linear slope before changepoint)[34]; this is consistent with the ~1/30 factor suggested by Faddy and Gosden[35]. This showed that both completely removing the feedback restraint on activation rate ($D/k = 0$) and halving the feedback restraint ($K \rightarrow 2K$) were consistent with the observed increase in dormant follicle count loss with age for both AMH -/- and AMH +/- mice, respectively (Fig 7).

We also modelled the effects of reducing AMH which accelerates menopause (Fig 7e) in a dose dependent manner. We mapped the effects of putative interventions that change each of the model parameters (atresia, feedback, initial reserve) and find that atresia parameters have the largest effect on menopause timing, followed by initial reserve; feedback parameters have a much smaller effect (Fig 7f).

Finally, we modeled combined interventions. AMH agonists can reduce accelerated menopause effect caused by removing an ovary or otherwise reducing the reserve (Fig 7g). Reducing the atresia rate is synergistic with AMH agonists and can delay menopause by years to decades (Fig 7h).

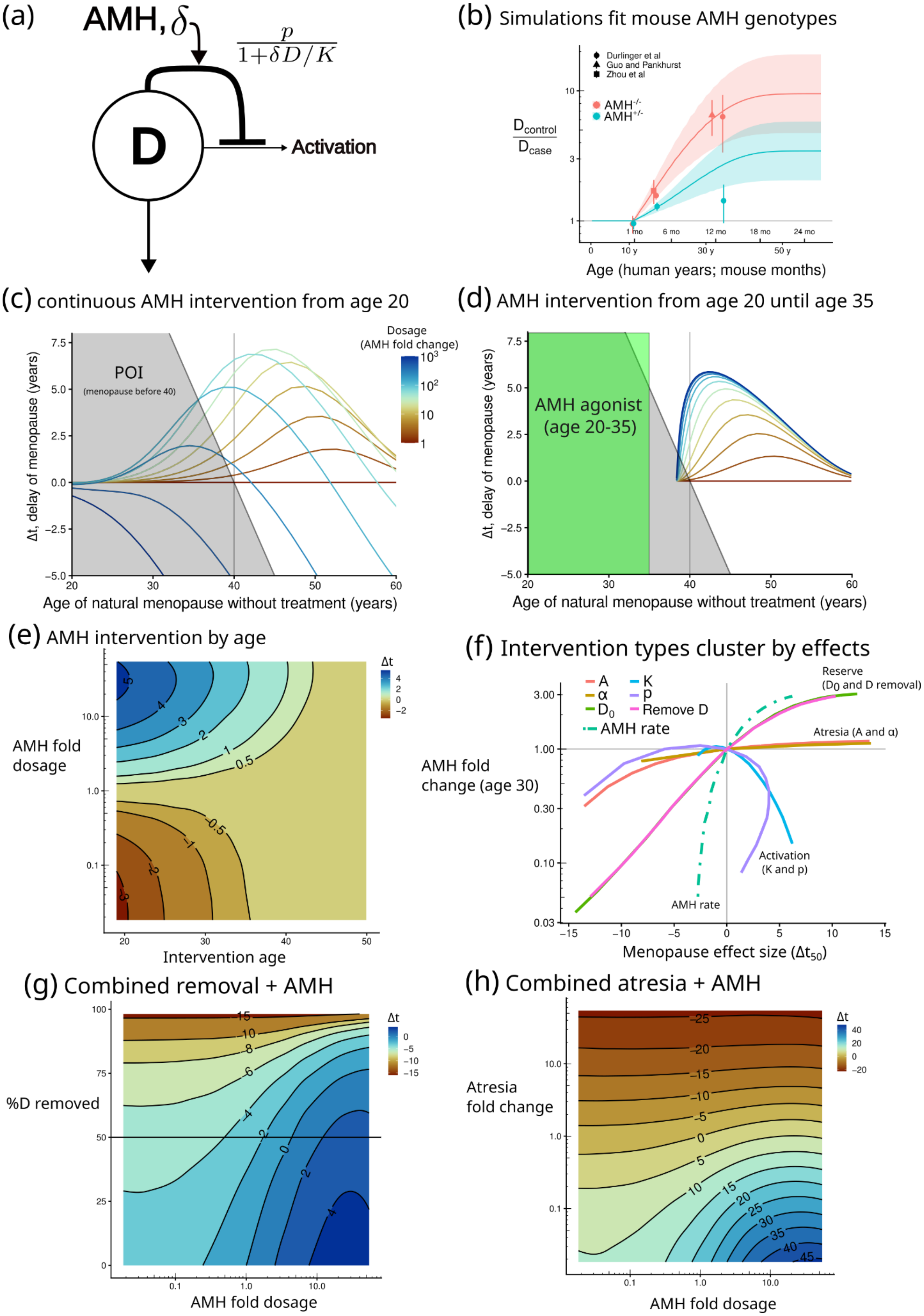

(a)
AMH, $\delta$
$\frac{p}{1+\delta D/K}$
D
Activation
(b) Simulations fit mouse AMH genotypes
Durlinger et al
Guo and Pankhurst
Zhou et al
$AMH^{-/-}$
$AMH^{+/-}$
$\frac{D_{control}}{D_{case}}$
10
3
1
1 mo 6 mo 12 mo 18 mo 24 mo
0 10 y 30 y 50 y
Age (human years; mouse months)
(c) continuous AMH intervention from age 20
POI
(menopause before 40)
Dosage
(AMH fold change)
$10^3$
$10^2$
10
1
Δt, delay of menopause (years)
7.5 5.0 2.5 0.0 −2.5 −5.0
20 30 40 50 60
Age of natural menopause without treatment (years)
(d) AMH intervention from age 20 until age 35
AMH agonist
(age 20-35)
Δt, delay of menopause (years)
7.5 5.0 2.5 0.0 −2.5 −5.0
20 30 40 50 60
Age of natural menopause without treatment (years)
(e) AMH intervention by age
AMH fold
dosage
10.0 1.0 0.1
5 4 3 2 1 0.5 −0.5 −1 −2 −3
Δt
4 2 0 −2
20 30 40 50
Intervention age
(f) Intervention types cluster by effects
A
α
$D_0$
K
p
Remove D
AMH rate
Reserve
($D_0$ and D removal)
Atresia (A and α)
Activation
(K and p)
AMH rate
AMH fold
change (age 30)
3.00 1.00 0.30 0.10 0.03
−15 −10 −5 0 5 10 15
Menopause effect size ($\Delta t_{50}$)
(g) Combined removal + AMH
%D removed
100 75 50 25 0
−15 −10 −8 −6 −4 −2 0 2 4
Δt
0 −5 −10 −15
0.1 1.0 10.0
AMH fold dosage
(h) Combined atresia + AMH
Atresia
fold change
10.0 1.0 0.1
−25 −20 −15 −10 −5 0 5 10 15 20 25 30 35 40 45
Δt
40 20 0 −20
0.1 1.0 10.0
AMH fold dosage

Fig 7. **Simulated effects of AMH agonists and other model parameters on observed serum AMH levels and menopause timing.** **(a)** Schematic of the inferred action of AMH. **(b)** We validated our model for AMH interventions by comparing full and partial mouse knockout predictions to digitized data[5,32,33]. We see excellent agreement in both shape and magnitude. We simulated homozygous AMH -/- and heterozygous AMH+/- as $K$=large number ($D/K = 0$; no AMH) and $K \rightarrow 2K$ (½ as much AMH), respectively, keeping the other parameters unchanged. Humans and mice were aligned at puberty (day 25 for mice, 11 years for humans); post-puberty time was scaled in mice by 1/24 to capture the faster follicle loss during the young phase[34]. **(c)** Model predicts that continuous AMH agonist from age 20 can reduce POI prevalence (premature ovarian insufficiency), especially in women with low endowment (x-axis) but depends on timing and dosage. Excessive AMH agonists can actually increase the prevalence of POI. **(d)** Giving instead a window of AMH agonist shows no increase in prevalence of POI at large doses, allowing women with lower endowment to benefit the most. Conditional average age of menopause given it is after age 35 (the gap is because of tail of distribution). **(e)** The largest effects on menopause timing ($\Delta t$) are seen when giving at early ages when reserve is large and there is more to spare from activation loss. **(f)** Type of intervention can be inferred from its effects on AMH versus menopause timing e.g. change one parameter at age 20 ($10^{-2}$–$10^{2}$-fold change). Reserve interventions ($D_0$, removal) have large menopause effects and large AMH effects. Atresia interventions (A, ɑ) have large menopause effects and small AMH effects. Germination interventions (p,K, AMH rate) have small, biphasic menopause effects and large AMH effects. Increasing AMH secretion rate (combined bK and bAMH) could increase AMH levels. **(g)** Combined effects of AMH intervention with removal (e.g. unilateral oophorectomy, black line). Intervention age 20. **(h)** Combined effects of AMH intervention with atresia reduction. Intervention age 20. Bands are 95% CI. (b) includes parameter uncertainty.

## Discussion

We present a minimal model of the ovarian reserve built on two processes: atresia at a rate that rises exponentially with age, and activation that is inhibited by AMH from growing follicles. This model can connect cellular processes and epidemiological observations. It explains features of human ovarian aging with a small number of biologically meaningful parameters. The parameters were obtained by fitting to histological follicle counts, AMH age dependence and the distribution of age at natural menopause. The model captures the accelerating decline of the ovarian reserve with age and its growing variation between women of the same age. The exponential rise in atresia with age explains the sharp upper limit of menopause age. The model suggests that loss of reserve is primarily due to activation until about age 45, and atresia dominates thereafter. It attributes about half of the variation in age at menopause to differences in initial ovarian endowment, which AMH feedback amplifies over time because women with a smaller reserve lose the feedback's protection at a younger age. The same feedback explains why removing one ovary advances menopause by about three years when done at age 20 but only by about one year near age 50. It also predicts that AMH receptor agonists would delay menopause most in women with low reserve, who are at risk of premature ovarian insufficiency. Finally, we find that the atresia rate rises with age at approximately the same exponential slope as human mortality and oocyte aneuploidy, linking ovarian aging to the dynamics of aging in the body as a whole.

Mathematical descriptions of the decline of ovarian reserve have a long history. Faddy et al. (1992)[9] proposed a bi-exponential "broken-stick" model with an abrupt acceleration of loss at about age 37.5. Faddy and Gosden (1996)[12] replaced the break with a per-follicle loss rate that increases smoothly as the reserve shrinks, and Hansen et al. (2008)[11] and Wallace and Kelsey (2010)[1] later fit power-law and double-Gaussian curves to histological counts. These mathematical functions are descriptive and do not have a mechanistic basis. More recently, Lawley, Johnson and colleagues (2024)[10] modelled primordial follicle activation as a stochastic random walk and linked menopause to gaps in the supply of growing follicles.

Notably, the Faddy–Gosden differential equation[12] has a similar mathematical structure to the present model: log-linear loss (at a constant rate) plus a saturating, Michaelis–Menten-like loss term. Here we give the latter term a mechanistic interpretation as AMH-mediated auto-inhibition of activation. We also add two features that previous studies lacked. The first is an atresia rate that rises exponentially with age $r(t) = A \exp(\alpha t)$. The second feature is variation between women in initial ovarian endowment. Together these features let a single model account at once for the accelerating decline of ovarian reserve and its growing variance with age, the left-skewed distribution of age at natural menopause and its upper limit. Earlier models had to attribute the variance of menopause age to a stochastic menopause threshold or leave it unexplained.

The present mechanistic model also makes predictions that descriptive models cannot. Because the feedback amplifies differences in endowment, the model predicts that the effect of losing reserve depends on age. This explains why unilateral oophorectomy advances menopause by several years when performed early but by only about a year near age 50. Previous models have substantially overestimated this effect[7], including the Faddy–Gosden differential equation[12] and the Hansen et al power-law[11] models.

A recent model by Lawley and Johnson (2026)[13] proposes that individual follicles exit the reserve independently at an exponentially increasing rate. This elegant model can explain the surprisingly modest effect of unilateral oophorectomy on menopause timing. However, the authors had difficulty fitting the late life curvature and dispersion of D, as well as the sharpness of the menopause distribution. The present model offers a potential resolution to this puzzle. Negative feedback amplifies initial differences in reserve, while exponentially rising atresia limits the resulting variation in menopause timing (and causes the sharp drop observed in D at late ages). The feedback also predicts that the effect of unilateral oophorectomy diminishes with age at surgery, providing a means to distinguish the two models experimentally.

Our model also predicts that AMH receptor agonists will delay menopause most in women with low reserve, including those at risk of premature ovarian insufficiency, and only modestly in women with higher than typical reserve. Margolskee and Selgrade (2013)[36] simulated exogenous AMH delaying menopause, but without variation between women they could not resolve this dependence on reserve.

A notable feature of the fitted model is that the atresia rate rises exponentially with age at a slope ($\alpha \approx 0.09$/year) close to two other exponential rates in human aging. One is the Gompertz slope of adult mortality, about 0.09/year (USA females 1990-2010)[19] (range 0.07-0.12 in human female populations[37]). The other is the slope of the age-related rise in oocyte and embryo aneuploidy estimated at 0.094 (95% CI: 0.090-0.099) /year[26].

The parallel with aneuploidy suggests that the age-dependent rise in atresia relates to accumulating genomic instability in the oocyte. Meiotic chromosome errors increase with maternal age largely through loss of sister-chromatid cohesion[38–41]. Aneuploidy rates were reduced by enhanced cohesion in aged mice[39], but the effect on fertility is still unknown. Aging oocytes display reduced DNA double-strand-break repair capacity, including BRCA1- and ATM-mediated repair[42]. Oocytes carrying DNA damage are eliminated by a CHK2–TAp63 checkpoint[43], providing a direct route from damage to follicle death. Consistent with this, genome-wide association studies of age at natural menopause are dominated by DNA damage-response genes[44,45].

In this view, atresia acts as a quality-control filter whose rate tracks a damage process within the oocyte, a single-cell analogue of the saturating-removal dynamics proposed to underlie the Gompertz law at the whole-body level[46,47].

Atresia originating from genomic instability is consistent also with the reduction of menopause age by alkylating chemotherapy which causes DNA damage[48]. Unlike removal of a single ovary, chemotherapy has a larger effect the later it is. This age-effect is captured by our model only when chemotherapy is assumed to affect atresia rate, by a multiplicative factor during the chemotherapy duration[29]. Since atresia rises exponentially with age, aging amplifies the effect of chemotherapy, making the DNA damage insult more toxic, causing a larger reduction in menopause age the later the treatment[6].

We hypothesize that the match between the atresia slope and the human mortality slope, both about 0.1/year, has an origin in evolutionary selection[49]. Selection on age-specific fecundity and on age-specific survival weakens with age in the same way in mathematical accounts[50,51]. Investment in maintaining the germline beyond the period in which the soma is likely to survive brings little fitness return, and the reverse holds as well[52]. This suggests the possibility that the selected rates of reproductive and somatic aging may be tuned to each other. Across species, reproductive and survival senescence co-vary[53], and in humans the fertile span may have been further shaped by post reproductive adaptive effects[54]. Testing whether the atresia and mortality slopes co-vary across species or populations would further test an evolved matching.

We find that about half of the determination of age of menopause is the initial ovarian reserve which varies by a factor of about ten between individuals. Initial endowment effects in other tissues may also have an impact on clinical phenotypes. One example is the pancreatic beta cell endowment which varies about 5-fold between individuals (adult production of new beta cells is thought to be negligible)[55,56]. Individuals with low beta cell endowment are predicted to have reduced maximal compensation ability for insulin resistance and thus higher risk of type 2 diabetes[55,57]. Similarly, initial nephron numbers vary between individuals and set the maximal capacity of the kidney[58].

The advent of geroscience raises the possibility of interventions to slow core aging processes in humans in the future. We predict that only geroscience interventions that slow the age-driven rise in atresia, rather than those that improve general robustness, can substantially shift the timing of menopause. Reductions in atresia rate by a factor of 50 can show fertility gains of up to 20 years.

Limitations of this study include the small, cross-sectional and largely Western autopsy datasets, the collapsing of the growing-follicle compartments into a single effective feedback term, and the absence of direct human measurements of activation rate against which to test the predicted split between activation and atresia. It is a theoretical mechanistic modelling study and its predictions await experimental tests.

Our minimal model provides a link between observed data and the three key components of ovarian reserve: heterogeneity in initial reserve, age-dependent atresia, and negative feedback. This provides a framework for understanding and predicting the effects of interventions.

# Methods

## Non-growing follicle (NGF) count data

We used non-growing follicle count data from 8 studies compiled by Wallace and Kelsey (2010)[1]. Points were digitized by hand. A non-growing follicle (NGF) is a primordial follicle defined as having a single layer of flattened or mixed flattened/cuboidal granulosa cells, with caveat as follows. Definitions vary in general and varied between studies. 5/8 studies defined a non-growing follicle as one with flattened granulosa cell layer or mixture of flattened with cuboidal, once all layers were cuboidal they were considered growing follicles[59]. The remaining 3/8 fetal studies did not discriminate between cuboidal and flattened and instead defined growing as having two or more layers of granulosa cells. We expect that this count will be essentially the same as infants likely have relatively few single-layer cuboidal cells.

## Menopause timing data (NHANES)

We used self-reported menopause status and timing from 12 biennial waves of cross-sectional data from the National Health And Nutrition Examination (NHANES) survey, years 1999-2022. We excluded pregnant females (N=1579). We excluded all women with known hysterectomy (N=7108). Self-reported age of menopause had a peak at exactly age 50 (over 3x more reported age 50 compared to either age 49 or age 51), likely reflecting uncertainty in timing[60], so we added 1 STD of Gaussian noise to adjust for this uncertainty. Final N=48954 (8075 post-menopause).

## Anti-Muellerian Hormone (AMH) data (NHANES)

We used lab measurement of AMH from 2 waves of the National Health And Nutrition Examination (NHANES) survey, years 2017 and 2021 (variable name: LBXAMH). We excluded pregnant females (N=1579). We excluded all women with known hysterectomy (N=7108). Final N=5388. The detection limit was inferred from the minimum observed value, 0.02.

## Heterogeneity in initial ovarian endowment, $D_0$

We included heterogeneity in initial endowment, $D_0$, using Gaussian quadrature by assuming log-normal (visually verified) and estimating starting points from the empirical mean/std for ages 0-25 months (median age: 1 month, IQR:0-25)[1]. We used grid size 7 for the initial estimate, 14 for the bootstrap estimates, and 101 for all subsequent statistics (results were not strongly dependent on grid size).

## Weighted profile likelihood function

We used the maximum likelihood approach to estimate optimal model parameters, then bootstrapped 100 times to obtain robust confidence intervals (median±1.96*median absolute deviation). As the data are of different types and from different sources we used a weighted likelihood function, dividing by the (approximate) N for each data source (D: 270, menopause timing: 8000, AMH: 4350).

There are two important points about the data to consider. (1) Wallace and Kelsey excluded the 0 count follicle data (0 count values are present in Hansen’s study[11] but were not included in Wallace and Kelsey’s), and (2) AMH has a lower limit of detection (LoD) of 0.02. We addressed (1) by fitting to the conditional mean, D given not menopausal, and compared to the unconditional fit – the two approaches estimated parameter sets that were not significantly different (all $p > 0.4$, z-test), indicating that the effect of these exclusions is small. We addressed (2) by adding a soft-plus detection function, log(AMH)=log(LoD) + 0.75(pmax(z, 0) + log1p(exp(-abs(z)))) where z=(log(AMH) - log(LoD)) / 0.75, where 0.75 provides smoothness for the optimizer without significantly changing the age-dependence (it has a small effect compared to a hard cutoff, that can been seen visually in AMH estimates from roughly age to 49-52, not shown).

The log-likelihood function we maximized is (all terms time-dependent),

$$l(\vec{\theta}) \equiv w_D \sum_i \ln N(\hat{D}; D, \sqrt{\hat{\sigma}_D^2 + \sigma_{D,n}^2}) + w_A \sum_i \ln N(\hat{A}; A, \sqrt{\hat{\sigma}_A^2 + \sigma_{A,n}^2}) + w_t \sum_i \hat{h}(t_i)^{\delta_i} \hat{S}(t_i),$$

where $\hat{D}(t)$ is the model mean dormant follicle count and $\hat{\sigma}_D(t)$ is the model standard deviation (we fit using the conditional mean and standard deviation, but this gives the same fits as the unconditional distribution); $\hat{A}(t)$ is the mean AMH including LoD and $\hat{\sigma}_A(t)$ is the model standard deviation; $\hat{h}(t)$ is the model menopause-free hazard and $\hat{S}(t)$ is the survival, $t_i$ is the event time and $\delta_i$ is the event indicator ($\delta_i = 0$ for censoring, $\delta_i = 1$ for menopause); $\sigma_{D,n} = 0.15$ is the count error; $\sigma_{A,n}$ is the AMH “noise” (non-heterogeneity variability, see Table 2); $w_D$=1/270; $w_A = 1/4350$;$w_t = 1/8000$ (weights were set to 1 when computing the BIC). We used the profile likelihood method to estimate the variance terms $\hat{\sigma}_D(t)$ and $\hat{\sigma}_A(t)$. All model estimates are based on the expectation value over initial reserve, computed using Gaussian quadrature (grid size 14 for fitting, 101 for final statistics).

Other people have already estimated the noise strength for D[24] (measurement noise) and indirectly via the intraclass correlation coefficient of AMH[61] (Table 2), so we included these in our final analysis as independent variance added to the estimated variance for each.

We converted the intraclass correlation coefficient of AMH to a noise term (all non-heterogeneity variation) as follows. We assumed AMH is log-normal (visually confirmed). We estimated the measurement noise in AMH using the observations from de Kat et al[61], they reported population level intraclass correlation coefficient $ICC = 0.87$ and log-scale $IQR = 0.95$ that implies total log-scale standard deviation of $STD = 0.70$ (for typical age, 30). Using $ICC = heterogeneity\ variance/total\ variance$ this yields a noise estimate of $noise = STD\sqrt{1 - ICC} = 0.25 \approx 0.3$ that we round to 1 significant figure. Where by heterogeneity we mean individual random effects.

**Table 2. Noise estimates.**

| **Measurement noise (log-scale, standard deviations)** |
| --- |

| Measurement | Noise | Source |
| --- | --- | --- |
| Dormant follicle histological counts (measurement noise) | 0.15 | Follicle count error from Charleston et al [24]. |
| AMH lab test (all non-heterogeneity variation) | 0.3 | Estimate from intraclass correlation coefficient of AMH (0.87) and total std (0.70)[61]. |

We performed all optimizations using the Multi-Level Single-Linkage algorithm that generates pseudorandom restarts to avoid being stuck in local minima, together with the Method of Moving Asymptotes gradient-based optimizer from the nloptr package[62]. For each basis choice we did an initial fit of 200 restarts times 200 gradient iterations, then we bootstrapped and refit using 200 restarts times 300 gradient iterations. The final fit was weakly bounded around the initial guess with a wide range of limits spanning -3 to 3 on the log scale (400-fold range) for all parameters except $\alpha$ that was fitted on the linear scale for the Gompertz model that we gave range -0.01 to 0.5 (~50-fold range).

AMH secretion changes with puberty as follicle stimulating hormone (FSH) secretion begins, increasing the size of growing follicles that increases their AMH secretion rate[16]. We accounted for this by scaling the AMH feedback term $K \rightarrow Kg(t)$, where $g(t)$ is a sigmoidal function centered at $t_0$=14 years with a width of 1.4 years that matches ovarian growth data[63] (SI Section S2). We use $\log(g(t)) = \log(g_0)(\text{Logit}[(t - t_0)/s] - 1)$ with s=1.4 (transition width 10%-90% is 6 years). $g_0$ was fitted and found to be comparable to observed secretion rates[16] (SI).

## Statistics

Computations were performed using R version 4.6.1.[64] All confidence intervals are 95%. Simulations used the parameters in Table 1 unless specified otherwise.

## Digitized data

Data were aggregated from a variety of publications, these are summarized in Table 3 below. Some data were digitized from figures, others were taken directly from tables.

**Table 3. Digitized data summary.**

| Data summary | Age range | n subjects | Fig | Source | Notes |
| --- | --- | --- | --- | --- | --- |
| Dormant follicle counts | 0-51 | 270 | 2 | Wallace and Kelsey[1] | Digitized by hand. |
| Aneuploidy rates from blastocyst using trophectoderm biopsy. | 22-49 | 15169 (2701 patients) | 2 | Franasiak et al[26] | We estimated errors using the Clopper and Pearson (1934) method[64], the last two data points were excluded as they had only ≤ 2 biopsies each (vs 1000/age at ages 32-39) |
| Unilateral oophorectomy spline fit | 20-40 | case: 548 control: 23082 | 5 | Brennand et al[27] | Δt figures digitized by Claude. Adjusted hazard rates are from their Table S3. |
| Unilateral oophorectomy single data point | 25-50 | case: 1148 control: 27582 | 5 | Rosendahl et al[28] | Adjusted hazard is from their text. Δt is from their Table 2. Ages are digitized from their Figure 3. |
| Menopause onset after chemotherapy | 0-35 | 597 | 6 | Swerdlow et al[29] | Copied from their Table 4, “≥6 cycles classic alkylating CT, no pelvic RT”. |
| Mouse AMH genotypes, dormant follicle counts | 0-13 mo | 12-15; 16;18 | 7 | Durlinger et al[5]; Guo and Pankhurst[32]; Zhou et al[33] | Digitized by hand. |

# Supplemental information for: A minimal model of the ovarian reserve and the effect of interventions

Glen Pridham[1], Tomer Levy[1], Yael Lebel[1], Avi Mayo[1], Yoav Hayut[1], Uri Alon[1,*]

[1]Dept. Molecular Cell Biology, Weizmann Institute of Science; Rehovot, 7610001, Israel

*Corresponding author. Email address: urialonw@gmail.com

## S1 Model selection

We compared the minimal model from the main text, here referred to as the dormant-inhibiting (DI) model, to one that includes a growing compartment, here referred to as the growing-inhibiting (GI) model. Additionally we considered three types of removal terms: Gompertz (log-linear), Weibull (powerlaw) or flexible spline. We found that the Gompertz DI model had the best overall performance as measured by BIC (Fig S1) and test (hold-out) log-likelihood. Several models performed similarly well for AMH prediction, whereas Gompertz DI was consistently the best for D and menopause timing.

The GI model includes a growing compartment, G, in steady-state that secretes AMH,

$$\frac{dD}{dt} = -r(t)D - \frac{p}{1+G/K}D,$$

$$\frac{dG}{dt} = -r_G G + \frac{p}{1+G/K}D.$$

We assume $\frac{dG}{dt} = 0$, therefore $G = \frac{p}{r_G}\frac{1}{1+G/K}D.$

Where $r_G$ is the removal rate of G, assumed to be constant in time, and is fitted along with the other parameters. The other parameters serve the same role as in the minimal model of the main text (a.k.a the DI model).

In Fig S2 we compare the learned atresia rates for the minimal model, that support Gompertz behaviour at older ages, ≥40, where the atresia term is most important. The spline apparently overfits, as seen by the large error bars at young ages. Nevertheless the spline and Gompertz models agree well past age 40, both having small error bars. The proximal cause for this disagreement at young ages and convergence at older ages is that the main feature in the data that atresia fits is the curvature at late ages, ≥40, as shown in Fig 2f.

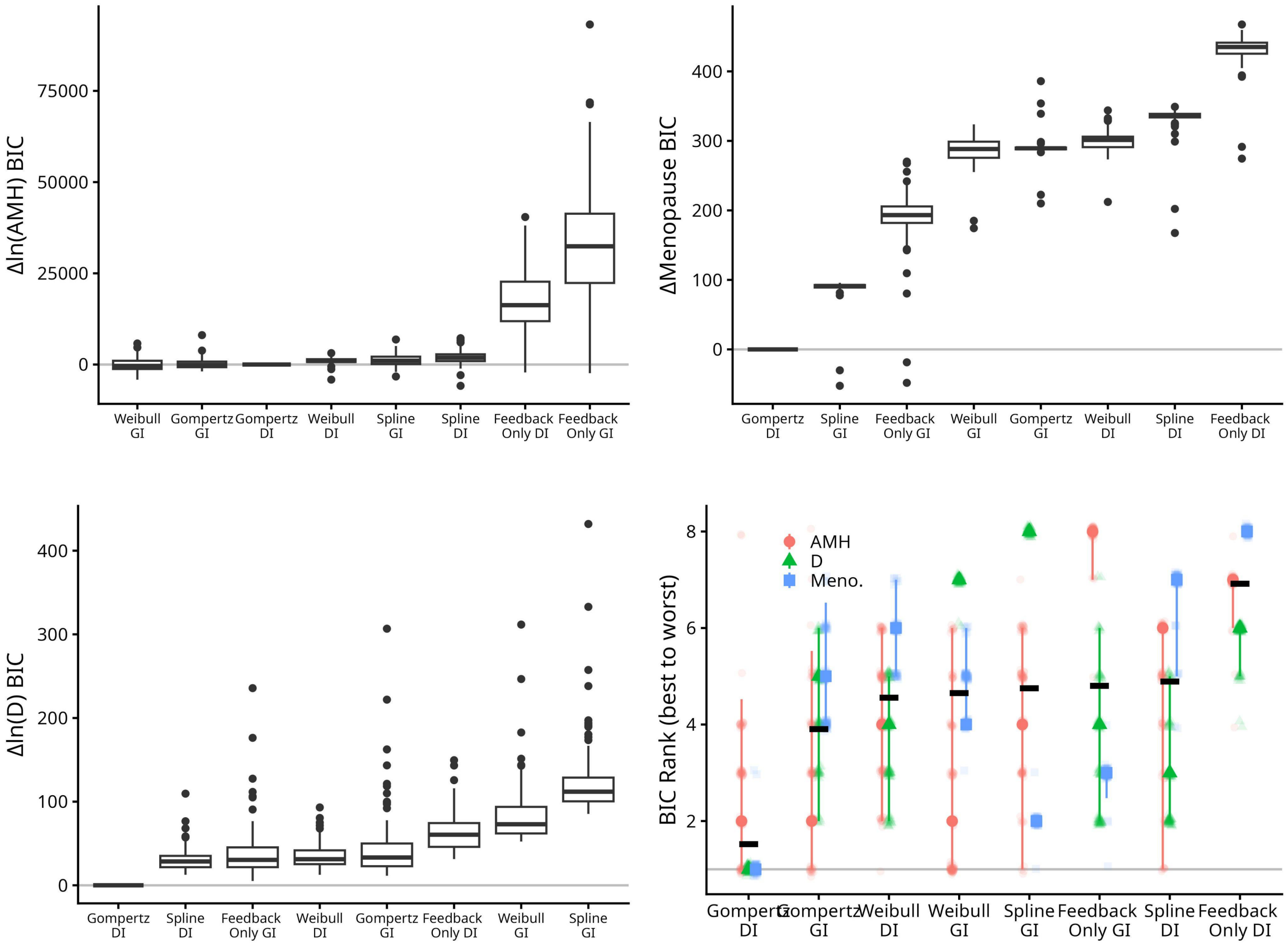

Fig S1. Model selection indicates that the Gompertz DI model performed best across measurements. Gompertz DI was reference for ΔBIC.

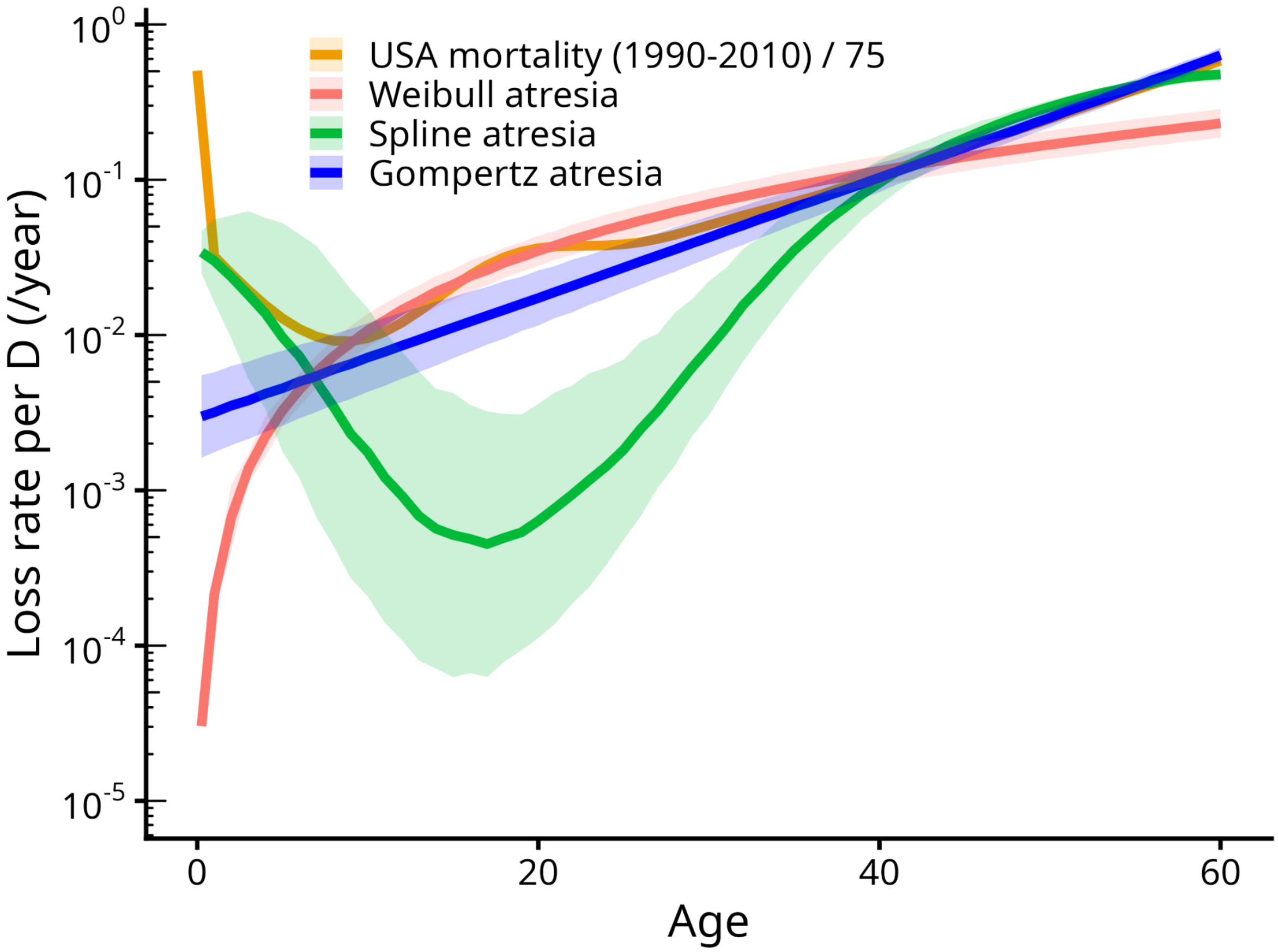

Fig S2. the flexible spline learns a similar late-life atresia as the Gompertz (log-linear) for the minimal model. Model selection shows Gompertz > Spline > Weibull preference.

## S2 AMH follicle secretion rate

We do not distinguish antral follicle size among the growing follicles, but AMH secretion rates differ by follicle size, with medium antral follicles being the dominant source[1,2]. This poses a problem at puberty since there is not enough FSH to support antral follicle growth to larger sizes. To account for this we introduce a phenomenological age-dependent secretion rate $\log(g(t)) = \log(g_0)(\text{Logit}[(t - t_0)/s] - 1)$, here we show how we estimated parameters $t_0 = 14$ and $s = 1.4$ using available data on AMH levels and ovarian volume in female children, and further that our empirical estimate of $g_0 = 1.8$ is consistent with data.

We compare our empirical estimate for $g_0$ to known differences between antral follicles by size, since FSH is required for large antral follicles but is only available after puberty. Jeppesen et al[1] report AMH = 0.025*small+0.103*medium-0.063*large, where there are 828 small, 521 medium and 114 large follicles. This implies normalized coefficients of AMH/N = 0.014*I(small) + 0.037*I(medium) - 0.0049*I(large) that yields AMH = 0.046*N for adults. Children have only small antral follicles so instead we predict AMH=0.025*N directly from the fits, implying a ratio of $g_0 = 0.046/0.025 = 1.8$ of AMH secretion efficiency in adults vs children.

For the timescale parameters ($t_0$ and $s$) we fitted to the log(AMH) values from NHANES (Fig). We used digitized median and IQR from Hagen et al as validation[3]. This is corroborated by ovarian volume measurements by Kelsey et al, who proposed that ovary growth is first stromal then due to antral follicle growth after puberty (~ age 10)[4]. Note that the latter portion of the ovarian volume is parallel to AMH levels from NHANES, Fig S3.

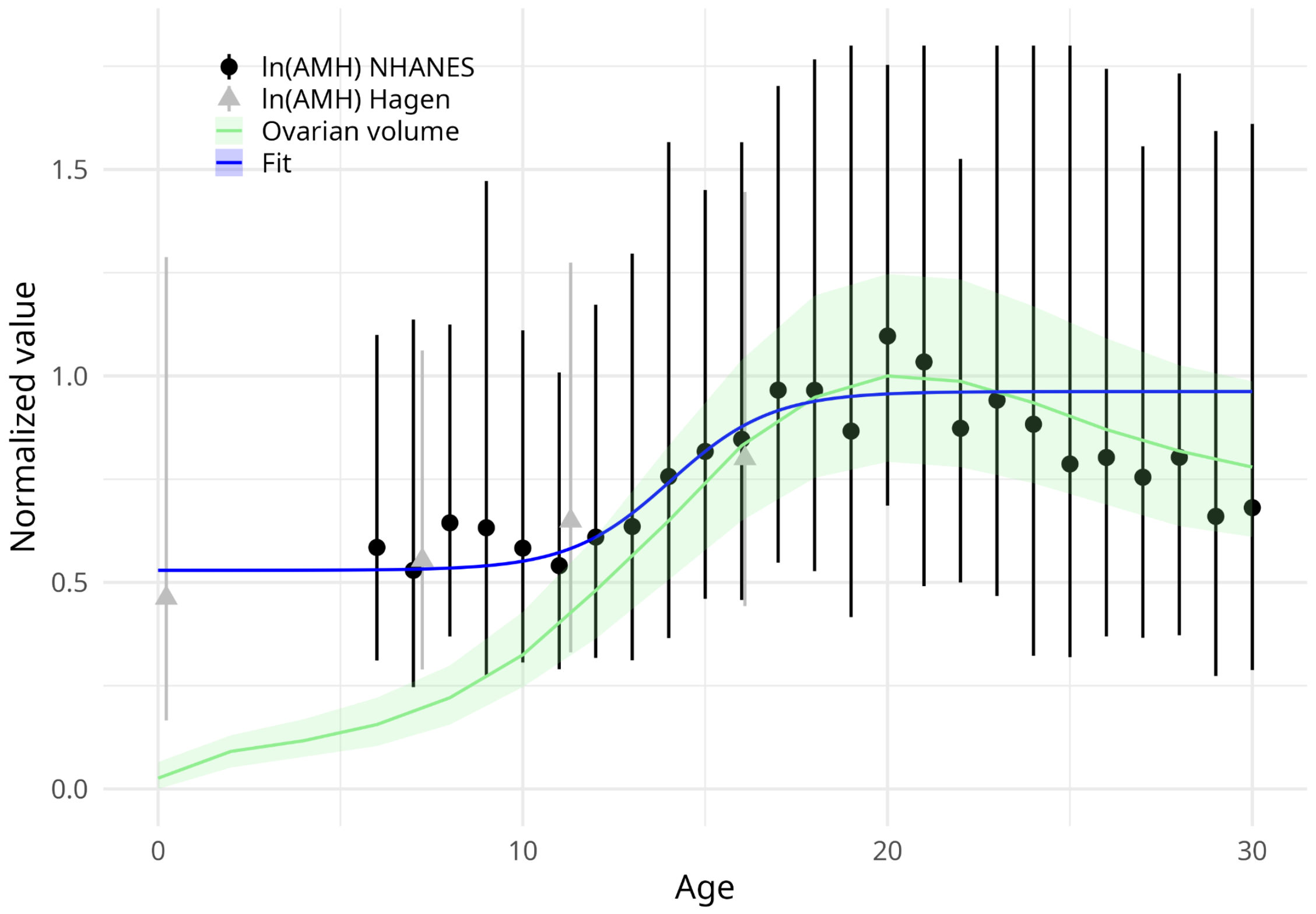

Fig S3. Secretion rate fit (blue) to NHANES captures changes in antral follicles after puberty (logit with center 14, scale 1.4). After menarche, FSH stimulates growth of antral follicles allowing them to reach larger sizes that secrete more AMH per follicle. Black points are AMH values are from NHANES used for fit. Grey points are AMH values from Hagen et al[3]. Ovarian volume is data fitted by Kelsey et al[4]. Bands are standard deviation (Hagen was scaled from IQR). y-axis was scaled to maximum value for ovarian volume and for mean between ages 19-23 for NHANES AMH; Hagen AMH was scaled to match NHANES (by eye).

## S3 Parameter identifiability

We visually checked for parameter non-identifiability. We plotted pairwise parameters across bootstrap replicates and looked for long contours that would indicate non-identifiability (Fig S4). Non-identifiable problems appear visually in pairwise parameter plots as elongated or curved ridges that run off to large values[5,6]. We observed no such structures. Instead we saw deep, localized contours, indicating that identifiability is not a major problem. Deviations from the central valley do occur but their rarity implies they’re a local minimum due to weak data from an unfavourable bootstrap or bad starting positions rather than an alternative minimum – recall that we used pseudorandom restarts for each bootstrap and explored a large region, 3 orders of magnitude. We also find that the error contours appear to be properly calibrated, since 5 (95% CI 1,10) points are expected outside of the range and that is visually approximately what we see.

By far the most concerning parameter correlations are seen between $\log(\alpha)$ and $A$ (Fig S4.12), that Spearman correlate across bootstraps at -0.96 (95% CI: -0.99 to -0.94). We hypothesized this correlation originated from using age, since it is uncentered this causes a correlation originating from the shared dependence on distance from 0. Mathematically we can rewrite these two parameters to remove this shared dependence on distance from 0 as $A \exp(\alpha t) = \exp(scale \cdot (t - location))$, where $scale = \alpha$ and $location = -\ln(A)/scale$ can be converted exactly. This greatly reduces the correlation between parameters. After we converted each bootstrap from $(A,\alpha)$ to $(location, scale)$ the correlation across bootstraps dropped to corr(location,scale)=-0.40 (95% CI: -0.58 to -0.21). This is illustrated in Fig S5. We conclude that the high correlation is most likely due to our mathematical convention as it can be greatly reduced by a simple transformation after estimation and therefore is likely not an identifiability problem.

Note that all parameters are compared on the log scale ($\alpha$ was fitted on the linear scale then convert).

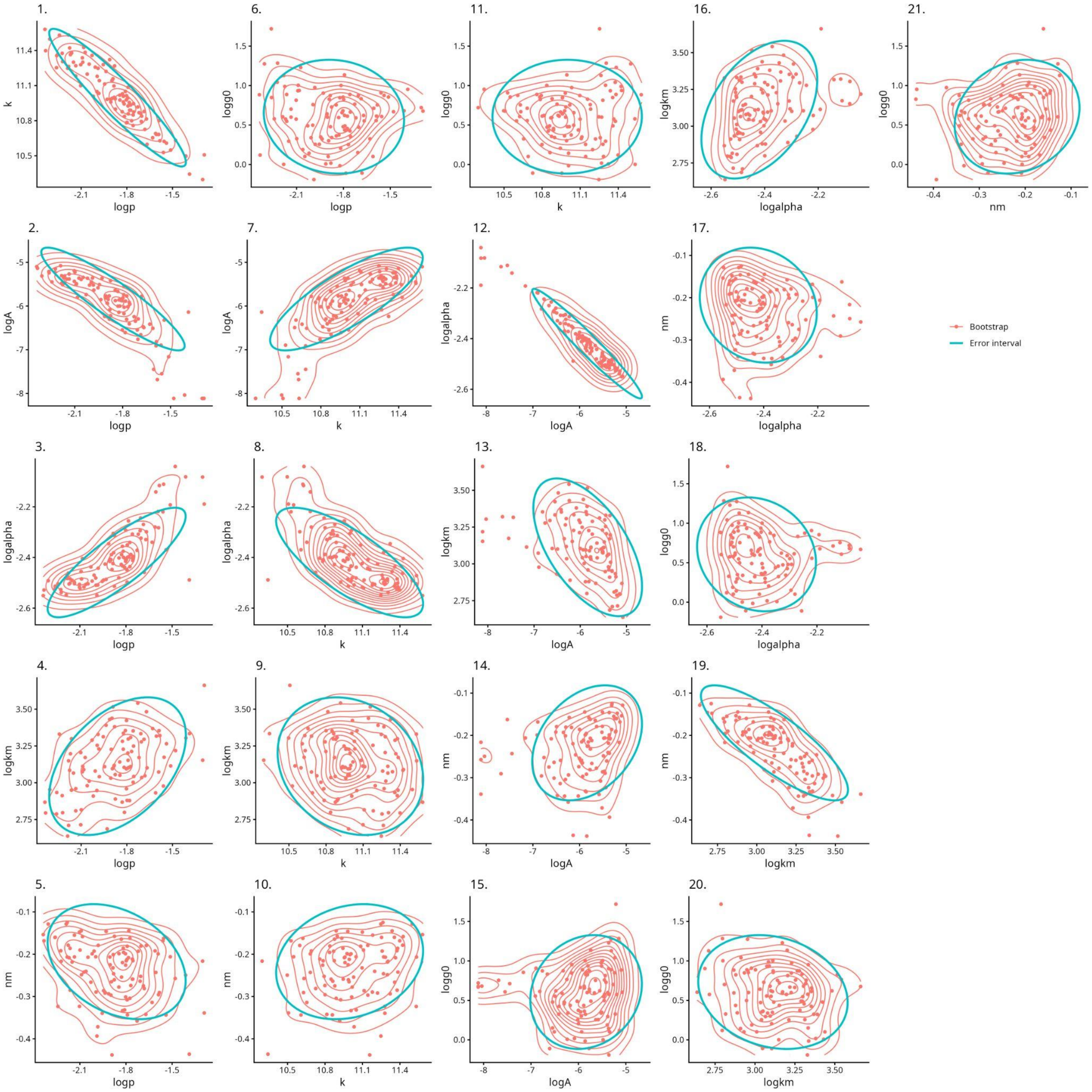

Fig S4. Identifiability appears to be adequate, with well-localized bootstrap replicates (red points) that reside within the reported 95% error interval (blue line). Pairwise parameter plots for 100 bootstraps. 1-10 points are expected by chance to lay outside the 95% contour. log is natural logarithm.

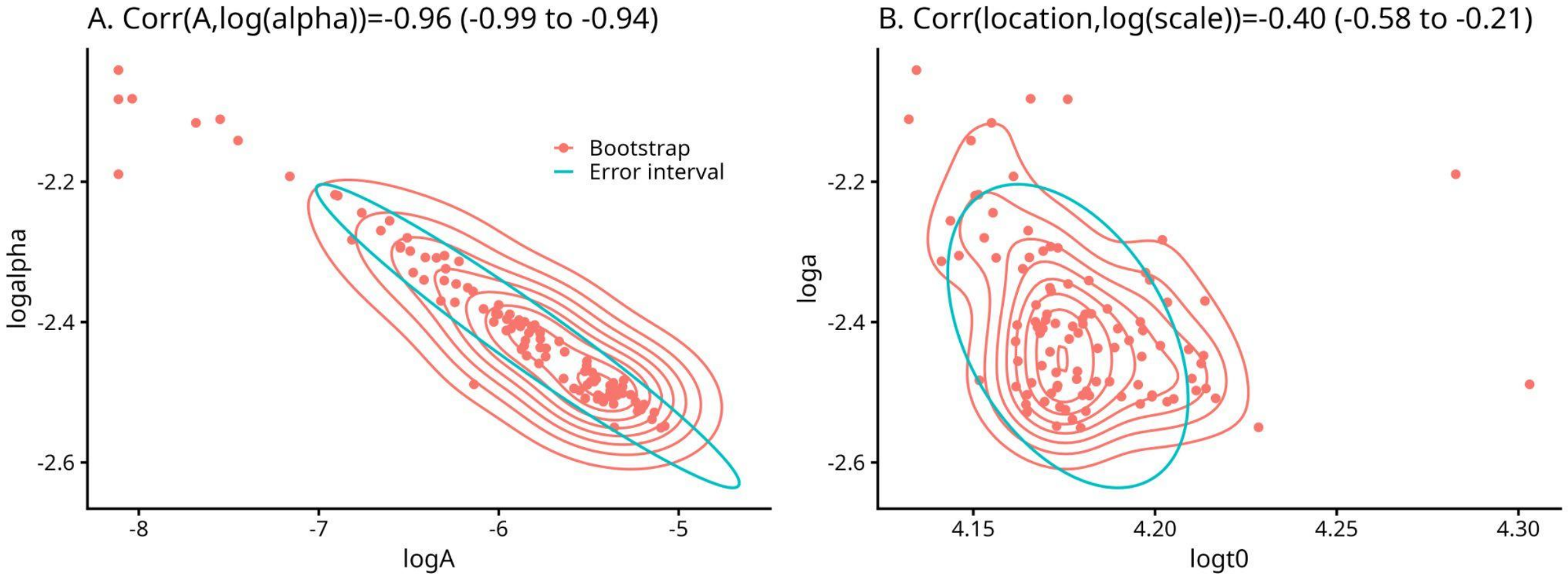

Fig S5. Correlations between parameters across bootstraps appears to be due to mathematical convention. In our convention (A, α) multiply the uncentered age giving them a mutual correlation since age is never less than 0 (A). In the mathematically-equivalent formulation (location, scale) we see greatly reduced correlations (B.) Where $A \exp(\alpha t) = \exp(scale \cdot (t - location)$. Spearman correlations.

## S4 AMH binding parameter 1/(1+(S/K)^n)

We estimated the Hill binding coefficient for AMH from published data. We interpret 1/(1+(S/K)^n) as being AMH-mediated with Hill coefficient n, justified by the mouse fit (Fig 7b) and Model Selection (SI). We found n=1 was consistent with these data. We digitized controls for activity vs AMH concentration data to estimate the Hill binding coefficient for AMH from: (1) Kawagishi et al[7] (their Figure 2 controls, all 7 experiments) mouse P19 embryonal carcinoma cells transfected with human AMHR2 and (2) Stocker et al[8] (their Figure 5E AMH-SCUT) in human COV434 ovarian carcinoma cells transfected with human AMHR2. Kawagishi reported normalized response, so we used iterative (10x) quasibinomial logistic regression to estimate the unknown normalization factor together with the halfway saturation K and Hill coefficient n, yielding n=1.3±0.2. We also fixed n=1 and fitted to Kawagishi for comparison. For Stocker we directly fitted using non-linear least-squares the model (nls in R[9]) bottom + scale / (1 + (k / x)^n) to yield estimate n=0.8±0.2. Both datasets agreed that n=1 visually fits their observations (Fig S6).

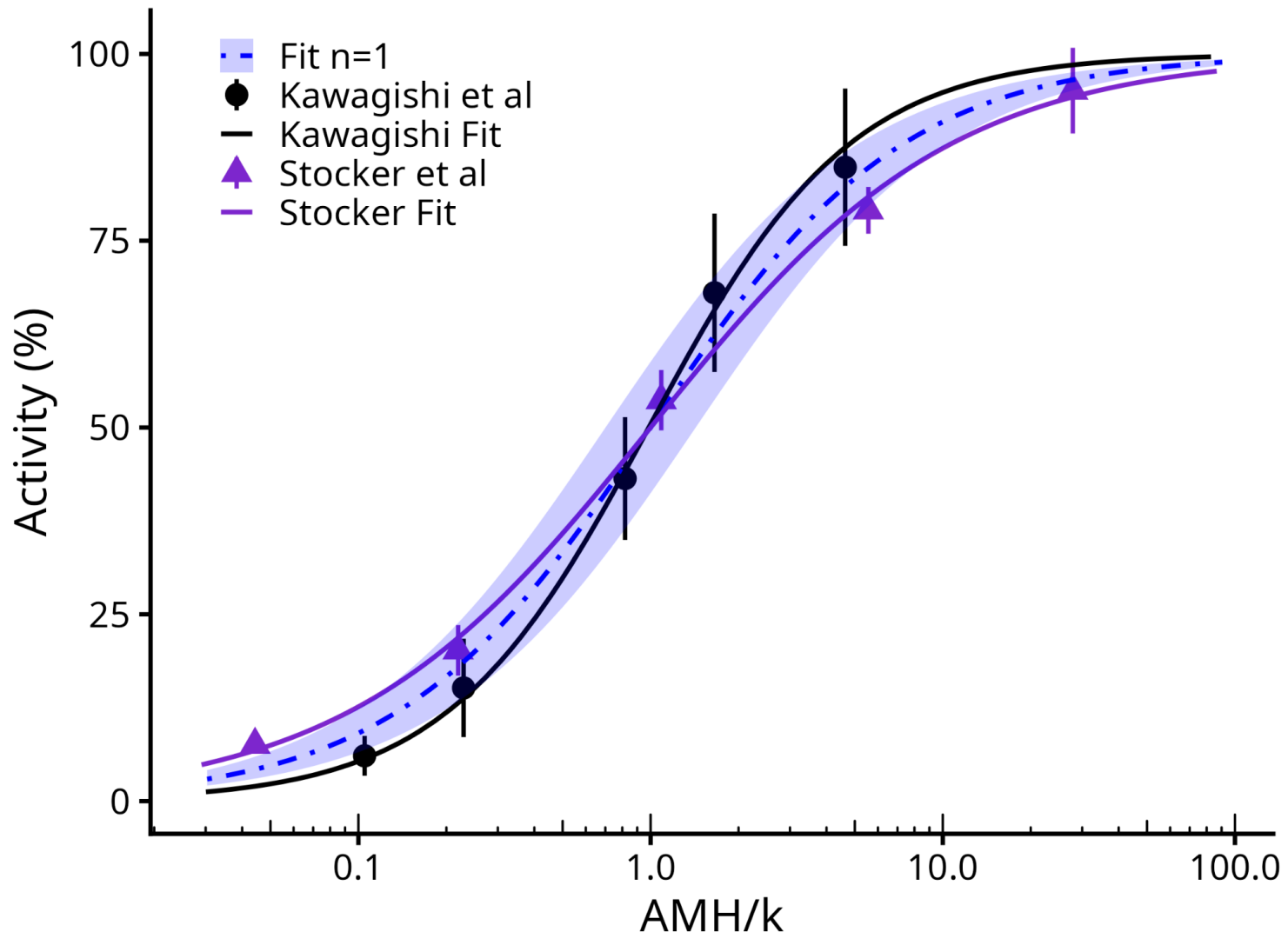

Fig S6. AMH binding coefficient $n=1$ (blue dot-dashed line) fits experimental data[7,8]. Direct estimates yielded $n=1.3\pm0.2$ for Kawagishi et al[7] and $n=0.8\pm0.2$ for Stocker et al[8]. Max activity for normalization was estimated by sigmoidal model fits.